\documentclass{article}

\usepackage{multirow} 
\usepackage{physics} 
\usepackage{bm} 

\newcommand{\E}[2][]{\mathbb{E}_{#1}\left[#2\right]}

\usepackage{microtype}
\usepackage{graphicx}
\usepackage{subcaption}
\usepackage{booktabs} 

\usepackage{hyperref}

\usepackage[preprint]{icml2027}

\usepackage{amsmath}
\usepackage{amssymb}
\usepackage{mathtools}
\usepackage{amsthm}

\usepackage[capitalize,noabbrev]{cleveref}

\theoremstyle{plain}

\theoremstyle{definition}

\theoremstyle{remark}

\usepackage[textsize=tiny]{todonotes}

\icmltitlerunning{ABG Denoising of Utility-Scale
IQP Circuits}

\begin{document}

\twocolumn[
  \icmltitle{Anchored Block Gibbs Denoising of Utility-Scale\\ Instantaneous Quantum Polynomial Circuits}



  \icmlsetsymbol{equal}{*}

  \begin{icmlauthorlist}
    \icmlauthor{Gennaro De Luca}{scai}
  \end{icmlauthorlist}

  \icmlaffiliation{scai}{School of Augmented Intelligence, Arizona State University, Tempe, AZ, USA}

  \icmlcorrespondingauthor{Gennaro De Luca}{gennaro.deluca@asu.edu}

  \icmlkeywords{Machine Learning, ICML}

  \vskip 0.3in
]



\printAffiliationsAndNotice{}  

\begin{abstract}
  Classically trained Instantaneous Quantum Polynomial (IQP) Quantum Circuit Born Machines (QCBMs) are scalable to large qubit counts during training, but hardware noise corrupts sampled bitstrings on noisy quantum processors, with standard expectation value and readout noise mitigators failing to effectively recover clean multi-qubit samples. This work introduces Anchored Block Gibbs (ABG) denoising, a training-free post-processing methodology that projects noisy Quantum Processing Unit (QPU) bitstrings onto a block factorized Boltzmann distribution while matching classically tractable IQP moments. For block size \(|b|\), exact \(2^{|b|}\) intra-block marginalization is performed to accelerate Markov Chain Monte Carlo (MCMC) mixing, while a closed-form least squares depolarizing estimator (\(\hat{\alpha}_{\mathrm{LS}}\)) adaptively anchors the surrogate to empirical QPU block marginals. Experiments were run on \texttt{ibm\_fez}, scaling from \(25\) to \(150\) qubits and up to \(1320\) \(CZ\) gates, achieving up to \(4.3\times\) lower \(6\)-qubit marginal total variation distance (TVD), up to \(8\times\) faster block sampling runtime, and up to \(117\times\) lower \(\mathrm{MMD}^2\) on trained IQP QCBMs.
\end{abstract}

\section{Introduction}
Instantaneous Quantum Polynomial (IQP) circuits are a special class of commuting circuits of particular interest in quantum computing research. Early work showed that certain IQP circuits are classically intractable to sample from \cite{Bremner_2016}, paving the way for work founded in promises of quantum advantage. While it remains unclear what practical use cases this circuit family may offer, research into IQP circuits has continued. From the quantum machine learning (QML) side, a class of generative models was implemented called Quantum Circuit Born Machines (QCBMs), which directly leverage Born's rule to represent a target probability distribution through the distribution of a quantum circuit \cite{Liu_2018}. Work on this class of models has shown their potential to generalize better than classical models in data-limited regimes \cite{gili2023quantumcircuitbornmachines,hibat2024framework}. The intersection of these two concepts is the IQP QCBM, a recently developed framework which leverages a special property of IQP circuits; namely, despite their classical sampling hardness, it is possible to classically estimate their expectation values \cite{nest2010simulatingquantumcomputersprobabilistic}. As a result, the class of "train classical; deploy quantum" models was born, allowing classical training even with thousands of qubits, circumventing one of the largest issues with QML models \cite{recioarmengol2026trainclassicaldeployquantum}. However, several issues remain, including barren plateaus, which many works have addressed \cite{shen2026characterizingtrainabilityinstantaneousquantum, lerch2026iqpbornmachinesdatadependent, deluca2026trainabilityiqpquantumcircuit}, and errors from the quantum hardware. Quantum errors, including noise, significantly impact the utility of IQP-QCBMs, causing deterioration of the signal in as few as \(50\) qubits.

There are several existing approaches to mitigating quantum errors, including zero-noise extrapolation (ZNE) \cite{Temme_2017}, probabilistic error cancellation (PEC) \cite{Temme_2017}, and matrix-free measurement mitigation (M3) \cite{Nation_2021}. ZNE and PEC, along with various other noise-mitigation techniques, focus on recovering accurate expectation values and are therefore ineffective for reducing noise in IQP-QCBM samples. M3, however, enables reduction of errors in samples, though it is restricted to mitigating state preparation and measurement (SPAM) errors that occur at the end of a circuit, such as readout errors. This work focuses on employing IBM's quantum hardware, specifically the IBM fez device \cite{javadiabhari2024quantumcomputingqiskit}. When transpiled to that device, the circuits tested in this work have between \(80\) (for a small \(25\)-qubit circuit) to \(1320\) (for a \(100\)-qubit \(4\) layer circuit) \(CZ\) gates, having on average approximately \(527\) \(CZ\) gates across all experiments. This quantity of gates produces errors that significantly exceed SPAM errors. Because readout mitigation only inverts terminal measurement noise, M3 leaves mid-circuit two-qubit gate errors uncorrected, yielding negligible improvement on deeper circuits (see Appendix~\ref{app:m3_results}).

To mitigate the issue of noise and enable the use of IQP QCBMs on current noisy quantum hardware, this work proposes a novel noise mitigation technique: Anchored Block Gibbs (ABG) denoising. This method is lightweight and training-free, and is applied directly to the bitstrings sampled from the quantum processing unit (QPU). It leverages the idea of block Gibbs sampling, but integrates an anchor which seeks to maintain the information present in the QPU samples. 

The anchor weight $\alpha \in [0, 1]$ is calibrated adaptively via closed-form least-squares estimation ($\hat{\alpha}_{\mathrm{LS}}$) under a global depolarizing model, acting as a self-calibrating diagnostic of hardware coherence. In the high-fidelity regime ($\hat{\alpha}_{\mathrm{LS}} \gtrsim 0.5$), ABG preserves empirical multi-qubit correlations from the QPU samples that low-order moment matching alone misses; past the hardware coherence horizon ($\hat{\alpha}_{\mathrm{LS}} \to 0$), it smoothly transitions into a purely classical moment-matching Block Gibbs sampler, preventing corrupted QPU correlations from degrading output quality.


In this work, a variety of experiments are run to test the ABG denoiser on the IBM fez device, with qubit counts ranging from \(25\) to \(150\) and varying levels of depth. Some tests train an IQP QCBM directly, while others generate random circuits. The novel contributions of this work are as follows:
\begin{enumerate}
    \item \textbf{Anchored Block Gibbs (ABG) Denoising:} A training-free, post-processing sampler that projects noisy QPU bitstrings onto a block-factorized Boltzmann distribution matching classically tractable IQP moments while accelerating MCMC mixing via exact intra-block marginalization. 
    \item \textbf{Closed-Form Fidelity Anchoring:} An analytical least-squares estimator \(\alpha\) that quantifies residual QPU signal under depolarizing noise, interpolating automatically between empirical QPU priors and noise-free moment matching.
    \item \textbf{Utility-Scale Hardware Validation:} Comprehensive benchmarking on IBM fez across \(25\) to \(150\) qubits, varying circuit depths, cyclic topologies, and trained IQP QCBMs, demonstrating consistent reductions in marginal total variation distance and \(\text{MMD}^2\).
\end{enumerate}

\section{Related Work}
\paragraph{Quantum Error Mitigation for Observables and Readout.}
Standard quantum error mitigation (QEM) techniques primarily target unbiased estimation of Pauli expectation values rather than generative bitstring sampling. Zero-noise extrapolation (ZNE)~\cite{Temme_2017, Kandala_2019} and probabilistic error cancellation (PEC)~\cite{Temme_2017, van2023probabilistic} form linear combinations of noisy circuit outputs to cancel gate noise, while Clifford data regression (CDR)~\cite{Czarnik_2021} fits empirical noise models using near-Clifford training circuits. However, because quasi-probability and extrapolation estimators yield weighted expectation values rather than valid probability distributions, they cannot produce denoised $N$-qubit bitstrings. Conversely, measurement error mitigation methods such as iterative Bayesian unfolding~\cite{nachman2020} and matrix-free measurement mitigation (M3)~\cite{Nation_2021} operate directly on bitstrings, but correct only terminal readout errors without accounting for circuit structure or mid-circuit gate noise. Anchored block Gibbs (ABG) denoising, however, leverages the classical tractability of IQP expectation values to guide the denoising in a manner more tailored to the specific circuit than the other approaches.

\paragraph{Machine Learning and Classical Post-Processing for Quantum Sampling.}
Several works employ classical machine learning to reconstruct or denoise quantum state distributions from measurement data, including restricted Boltzmann machines~\cite{Torlai_2018}, autoregressive neural networks~\cite{Cha_2021}, and variational neural error mitigation~\cite{Bennewitz_2022}. Classical shadows~\cite{Huang_2020} similarly enable efficient observable prediction from randomized measurements without full tomography. While expressive, neural post-processing requires per-circuit gradient-based optimization that struggles to scale reliably to \(100+\) qubits, and shadow tomography targets observable estimation rather than global bitstring generation. In contrast, ABG is a training-free, convex moment-matching approach that scales cleanly to \(150\) qubits. Moreover, rather than learning the full distribution from noisy data alone, ABG enforces exact low-body moments directly from the circuit while selectively incorporating empirical higher-order correlations when QPU fidelity permits.

\paragraph{Block Gibbs Sampling and Graphical Model Moment Matching.}
In classical statistical machine learning, maximum-entropy moment-matching~\cite{jaynes1957information, wainwright2008graphical} projects target marginals onto exponential-family Boltzmann distributions, while Block Gibbs sampling~\cite{koller2009probabilistic} accelerates Markov chain mixing by jointly resampling strongly coupled variable clusters. Classical moment matching implicitly assumes a uniform base measure over bitstrings, discarding higher-order correlations absent from the chosen sufficient statistics. ABG extends this framework to noisy quantum sampling by anchoring the Boltzmann distribution to the empirical QPU block prior as weighted by \(\alpha\).

\paragraph{Classical Approximate Samplers and Tensor Networks.} While 1D and quasi-1D quantum circuits with bounded entanglement can be sampled classically via matrix product states (MPS) \cite{Schollwock_2011} or exact tensor-network contraction, tensor-network complexity scales exponentially with the treewidth of the interaction graph \cite{Markov_2008}, rapidly becoming intractable on 2D heavy-hex or non-planar IQP topologies. Because ABG relies solely on local block updates over disjoint variable clusters and classically tractable Pauli-$Z$ moments, its per-sweep complexity depends only on the chosen block size $\vert{}b\vert{}$ rather than global graph treewidth, making it directly applicable to arbitrary hardware topologies.

\section{Anchored Block Gibbs Denoising}
\subsection{IQP Target Distribution}
Instantaneous Quantum Polynomial (IQP) circuits are quantum circuits formed from a layer of Hadamard gates, followed by any number of gates diagonal in the Z-basis, and then a final layer of Hadamards. An n-qubit IQP circuit can be formally defined as
\begin{equation}
    \ket{\psi(\bm{\theta})} := H^{\otimes n}D_Z(\bm{\theta})H^{\otimes n}\ket{0}^{\otimes n},
\end{equation}
where \(D_Z\) is a product of gates diagonal in the Z-basis and \(\bm{\theta}=\{\theta_1, \theta_2,\dots, \theta_k\}\) are optional parameterization angles. The expectation value of such a circuit can be exactly computed or estimated via Monte Carlo sampling using
\begin{equation} \label{eq:model_exp}
    \langle Z_a \rangle_{\bm{\theta}} = \E[z \sim U]{\cos \left( \sum_j \theta_j (-1)^{g_j \cdot z}(1-(-1)^{g_j \cdot a}) \right)},
\end{equation}
where \(g_j \in \{0,1\}^n\) represents the generator bitstring defining the \(j\)-th IQP circuit gate, \(a \in \{0,1\}^n\) is a bitstring specifying the non-identity positions of a Z-basis observable, and the bitstrings \(z\) are sampled from the uniform distribution \(U\) \cite{recioarmengol2026trainclassicaldeployquantum}. Notably, only generators with indices \(j \in \Gamma(a)\) contribute to the expectation value, with \(\Gamma(a)=\{j : g_j \cdot a \equiv 1 \pmod 2\}\) being the reverse light cone of the circuit, i.e., the set of generators which align with the observable an odd number of times and thus anti-commute with the conjugated observable \(X_a = H^{\otimes n}Z_a H^{\otimes n}\) \cite{deluca2026trainabilityiqpquantumcircuit}.

\subsection{Problem Setup}
Given an IQP circuit \(\ket{\psi(\bm{\theta})}\), \(S\) noisy bitstring samples \(\{\mathbf{x}^{(r)}\}_{r=1}^S \subset \{0,1\}^n\) are obtained from a quantum processing unit (QPU) and mapped to Ising spin configurations \(\mathcal{D} = \{\mathbf{s}^{(r)}\}_{r=1}^S \subset \{\pm 1\}^n\) via \(\mathbf{s}^{(r)} = \mathbf{1} - 2\mathbf{x}^{(r)}\).

The Anchored Block Gibbs (ABG) denoiser takes as input the noisy spin dataset \(\mathcal{D}\), the circuit generators \(\{g_j\}\), and the angles \(\bm{\theta}\) (summarized end-to-end in Algorithm~\ref{alg:abg}). Optionally, it accepts a disjoint partition \(\mathcal{B} = \{b_1, \dots, b_B\}\) of the qubit indices \(\{1, \dots, n\}\) into blocks (defaulting to single-qubit blocks \(b_i = \{i\}\)). When a uniform block size \(|b|\) does not divide the qubit count, the partition instead consists of \(\lfloor n/|b|\rfloor\) contiguous blocks of size \(|b|\) plus one trailing remainder block of size \(n \bmod |b|\) containing the highest-indexed qubits.

Let \(\mathcal{C} = \{g_j : \|g_j\|_1 \ge 2\}\) denote the multi-qubit circuit generators, and let \(\mathcal{G} = \{a \in \{0,1\}^n : \|a\|_1 = 1\} \cup \mathcal{C}\) denote the full set of target observables (all single-qubit observables plus all multi-qubit circuit couplings). For each observable \(a \in \mathcal{G}\), we define the spin parity product as \(\phi_a(\mathbf{s}) = \prod_{q:\, a_q = 1} s_q\), the exact noiseless target \(\mu_a^{\star} = \langle Z_a \rangle_{\bm{\theta}}\) computed via exact summation over the reverse light-cone \(\Gamma(a)\) in Equation~\ref{eq:model_exp}, and the empirical QPU moment \(\hat{\mu}_a^{\text{QPU}} = \frac{1}{S}\sum_{r=1}^S \phi_a(\mathbf{s}^{(r)})\).

\subsection{Depolarizing Fidelity Estimation (\texorpdfstring{\(\hat{\alpha}_{\text{LS}}\)}{alpha})}
Under an n-qubit global depolarizing channel \(\mathcal{E}(\rho) = \alpha \rho + (1-\alpha) I/2^n\), multi-qubit Pauli-\(Z\) correlators \(Z_c\) decay linearly as \(\langle Z_c \rangle_{\text{QPU}} \approx \alpha \langle Z_c \rangle_{\bm{\theta}}\). To measure how much signal the QPU retains prior to denoising, we estimate a global fidelity factor \(\hat{\alpha}_{\text{LS}} \in [0, 1]\) via clipped ordinary least squares over all multi-qubit couplings \(c \in \mathcal{C}\)  (setting \(\hat{\alpha}_{\text{LS}} = 0\) if \(\sum_{c \in \mathcal{C}} (\mu_c^\star)^2 < 10^{-12}\)):
\begin{equation} \label{eq:alpha_ls}
    \hat{\alpha}_{\text{LS}} = \operatorname{clip}\!\left( \frac{\sum_{c \in \mathcal{C}} \mu_c^{\star} \, \hat{\mu}_c^{\text{QPU}}}{\sum_{c \in \mathcal{C}} (\mu_c^{\star})^2},\; 0,\; 1 \right).
\end{equation}
This scalar serves as an adaptive anchor; when hardware fidelity is high (\(\hat{\alpha}_{\text{LS}} \to 1\)), empirical local correlations from the spin dataset \(\mathcal{D}\) are strongly preserved. As circuit size or depth grows and hardware noise dominates (\(\hat{\alpha}_{\text{LS}} \to 0\)), the denoiser smoothly falls back to exact moment constraints.

\subsection{Empirical Log-Anchor}
To preserve higher-order local correlations from the QPU samples while enforcing exact low-order expectations, we model the denoised spin distribution \(P_{\mathbf{w}}(\mathbf{s})\) as an Energy-Based Model (EBM) with learnable weights \(\mathbf{w} = \{w_a\}_{a \in \mathcal{G}}\). For each block \(b \in \mathcal{B}\), let \(\mathbf{s}_b \in \{\pm 1\}^{|b|}\) denote the sub-vector of spins in \(b\), and let \(\hat{p}_{\mathcal{D}}(\mathbf{s}_b)\) be its empirical marginal probability in \(\mathcal{D}\). We anchor the EBM to these empirical block marginals via
\begin{equation} \label{eq:abg_joint}
    P_{\mathbf{w}}(\mathbf{s}) \propto \exp\!\left( \sum_{a \in \mathcal{G}} w_a \phi_a(\mathbf{s}) + \sum_{b \in \mathcal{B}} \ell_b(\mathbf{s}_b) \right),
\end{equation}
where \(\ell_b(\mathbf{s}_b) = \hat{\alpha}_{\text{LS}} \ln(\hat{p}_{\mathcal{D}}(\mathbf{s}_b) + 10^{-6})\) is a static \emph{hardware log-anchor}. Adding \(\ell_b(\mathbf{s}_b)\) in log-space weights the base measure by approximately \((\hat{p}_{\mathcal{D}}(\mathbf{s}_b))^{\hat{\alpha}_{\text{LS}}}\), injecting non-parametric correlations up to order \(|b|\) directly from the QPU.

\subsection{Block Gibbs Inference}
To sample from \(P_{\mathbf{w}}(\mathbf{s})\), we use Block Gibbs sampling, iteratively resampling each block \(\mathbf{s}_b\) conditioned on the remaining spins \(\mathbf{s}_{-b}\). Any energy term in Eq.~\eqref{eq:abg_joint} disjoint from \(b\) is constant with respect to \(\mathbf{s}_b\) and cancels out, leaving only observables that touch \(b\). These partition into two disjoint sets: the interior observables \(\mathcal{G}_{\text{int}}(b) = \{a \in \mathcal{G} : a_q = 0 \;\forall q \notin b\}\) supported entirely inside \(b\), and the boundary couplings \(\mathcal{C}_{\text{bnd}}(b) = \{c \in \mathcal{C} : \exists\, q \in b,\, r \notin b \text{ with } c_q = c_r = 1\}\) straddling \(b\) and its exterior. For any observable \(a \in \mathcal{G}\), restricting the parity product to coordinates inside \(b\) gives \(\phi_a(\mathbf{s}_b) := \prod_{q \in b:\, a_q = 1} s_q\) and outside \(b\) gives \(\phi_a(\mathbf{s}_{-b}) := \prod_{r \notin b:\, a_r = 1} s_r\), so that \(\phi_a(\mathbf{s}) = \phi_a(\mathbf{s}_b)\phi_a(\mathbf{s}_{-b})\).

Conditioned on the exterior spins \(\mathbf{s}_{-b}\), the exact conditional distribution over all \(2^{|b|}\) configurations \(\mathbf{s}_b \in \{\pm 1\}^{|b|}\) is
\begin{equation} \label{eq:block_cond}
    P_{\mathbf{w}}(\mathbf{s}_b \mid \mathbf{s}_{-b}) = \frac{\exp\big(\eta_b(\mathbf{s}_b \mid \mathbf{s}_{-b})\big)}{\sum_{\mathbf{s}'_b \in \{\pm 1\}^{|b|}} \exp\big(\eta_b(\mathbf{s}'_b \mid \mathbf{s}_{-b})\big)},
\end{equation}
with exact block logit
\begin{equation} \label{eq:block_logit}
\begin{split}
    \eta_b(\mathbf{s}_b \mid \mathbf{s}_{-b}) &= \underbrace{\sum_{a \in \mathcal{G}_{\text{int}}(b)} w_a \phi_a(\mathbf{s}_b) + \ell_b(\mathbf{s}_b)}_{\text{static intra-block score}} \\
    &\quad + \sum_{c \in \mathcal{C}_{\text{bnd}}(b)} w_c \, \phi_c(\mathbf{s}_{-b}) \, \phi_c(\mathbf{s}_b).
\end{split}
\end{equation}
Because \(|b|\) is small (e.g., \(|b| \le 6\), so \(2^{|b|} \le 64\)), Eq.~\eqref{eq:block_cond} evaluates the exact conditional probabilities over all intra-block states in a single vectorized operation. Updating all \(|b|\) spins simultaneously during Block Gibbs sweeps allows strongly coupled clusters to flip together without crossing single-spin energy barriers, mitigating critical slowing down. When \(\bigcup_{b \in \mathcal{B}} \mathcal{C}_{\text{bnd}}(b) = \emptyset\), the boundary term vanishes, blocks decouple completely, and Eq.~\eqref{eq:block_cond} yields exact independent block marginals without MCMC.

\subsection{Moment-Matching Optimization}
We fit \(\mathbf{w}\) by minimizing the Kullback--Leibler divergence \(D_{\text{KL}}(P^\star \,\|\, P_{\mathbf{w}})\) from a target distribution \(P^\star\) matching the noiseless IQP moments \(\{\mu_a^{\star}\}_{a \in \mathcal{G}}\). Because Eq.~\eqref{eq:abg_joint} forms an exponential family anchored at the empirical block base measure, the negative gradient with respect to \(w_a\) is the moment residual \(\mu_a^{\star} - \mathbb{E}_{P_{\mathbf{w}}}[\phi_a(\mathbf{s})]\), yielding the iteration-\(t\) update
\begin{equation} \label{eq:moment_update}
    w_a^{(t+1)} = w_a^{(t)} + \lambda_t \big(\mu_a^{\star} - \bar{\mu}_a^{(t)}\big), \quad \forall a \in \mathcal{G}.
\end{equation}
When blocks are decoupled, \(\bar{\mu}_a^{(t)} = \mathbb{E}_{P_{\mathbf{w}^{(t)}}}[\phi_a(\mathbf{s})]\) is evaluated analytically from Eq.~\eqref{eq:block_cond} using a constant step size \(\lambda_t = \lambda_0\). When boundary couplings exist, \(\bar{\mu}_a^{(t)}\) is estimated from \(M_{\text{train}}\) sequential Block Gibbs sweeps following \(T_{\text{train}}\) burn-in sweeps, and an exponential decay \(\lambda_t = \lambda_0 (0.985)^t\) is applied to damp Monte Carlo gradient variance. Once \(\mathbf{w}\) converges, denoised spin configurations are drawn directly from the exact block marginals (when decoupled) or via Block Gibbs sampling from \(P_{\mathbf{w}}(\mathbf{s})\) and mapped back to bitstrings, completing the functionality of Algorithm~\ref{alg:abg}.

\begin{algorithm}[t]
\caption{Anchored Block Gibbs (ABG) Denoising}
\label{alg:abg}
\begin{algorithmic}[1]
\REQUIRE Noisy QPU bitstrings \(\{\mathbf{x}^{(r)}\}_{r=1}^S\), IQP generators \(\{g_j\}\) and angles \(\bm{\theta}\), block partition \(\mathcal{B}\), learning rate \(\lambda_0\), epochs \(E\), training samples \(M_{\text{train}}\), burn-in sweeps \(T_{\text{train}}\), output count \(S_{\text{out}}\).
\ENSURE Denoised bitstrings \(\{\tilde{\mathbf{x}}^{(r)}\}_{r=1}^{S_{\text{out}}}\).
\STATE Convert bitstrings to spins \(\mathcal{D} = \{\mathbf{s}^{(r)} = \mathbf{1} - 2\mathbf{x}^{(r)}\}_{r=1}^S\).
\STATE Compute exact targets \(\{\mu_a^\star\}_{a \in \mathcal{G}}\) via Eq.~\eqref{eq:model_exp} and empirical moments \(\{\hat{\mu}_a^{\text{QPU}}\}_{a \in \mathcal{G}}\) from \(\mathcal{D}\).
\STATE Estimate depolarizing fidelity \(\hat{\alpha}_{\text{LS}}\) via Eq.~\eqref{eq:alpha_ls} and compute static log-anchors \(\ell_b(\mathbf{s}_b) = \hat{\alpha}_{\text{LS}}\ln(\hat{p}_{\mathcal{D}}(\mathbf{s}_b) + 10^{-6})\) for all \(b \in \mathcal{B}\).
\STATE Initialize \(\mathbf{w}^{(0)} \leftarrow \mathbf{0}\).
\FOR{\(t = 0\) to \(E - 1\)}
    \IF{\(\bigcup_{b \in \mathcal{B}} \mathcal{C}_{\text{bnd}}(b) = \emptyset\)}
        \STATE Compute \(\bar{\mu}_a^{(t)} = \mathbb{E}_{P_{\mathbf{w}^{(t)}}}[\phi_a(\mathbf{s})]\) analytically via Eq.~\eqref{eq:block_cond} and set \(\lambda_t \leftarrow \lambda_0\).
    \ELSE
        \STATE Run a Block Gibbs chain for \(T_{\text{train}}\) burn-in sweeps and collect \(M_{\text{train}}\) post-burn-in sweeps via Eq.~\eqref{eq:block_cond} to estimate \(\bar{\mu}_a^{(t)}\), and set \(\lambda_t \leftarrow \lambda_0 (0.985)^t\).
    \ENDIF
    \STATE Update \(w_a^{(t+1)} \leftarrow w_a^{(t)} + \lambda_t(\mu_a^\star - \bar{\mu}_a^{(t)})\) for all \(a \in \mathcal{G}\).
\ENDFOR
\STATE Sample \(S_{\text{out}}\) denoised spin configurations \(\{\tilde{\mathbf{s}}^{(r)}\}_{r=1}^{S_{\text{out}}}\) from \(P_{\mathbf{w}^{(E)}}(\mathbf{s})\) (exact marginals if decoupled, else Block Gibbs) and map back via \(\tilde{\mathbf{x}}^{(r)} = (\mathbf{1} - \tilde{\mathbf{s}}^{(r)})/2\).
\end{algorithmic}
\end{algorithm}

\section{Experiments and Results}
\subsection{Experimental Setup}
All experiments were run on \texttt{ibm\_fez}, which is a \(156\)-qubit Heron r2 system \cite{javadiabhari2024quantumcomputingqiskit}. Four sets of experiments were executed, all using \(4000\) shots (i.e., \(4000\) samples). The circuits were all transpiled using optimization level \(1\). All experiments are repeated over three seeds.

The baseline circuit used for the first two sets of experiments and the IQP QCBM architecture is an IQP circuit with \(RZ\) gates on every qubit, \(RZZ\) on every pair of adjacent qubits, and \(RZZZ\) gates on disjoint sets of adjacent qubits (e.g., qubits \(0,1,2\), qubits \(3, 4, 5\), etc.). As Qiskit does not natively support the three-qubit \(RZZZ\) gate, it is instead implemented using four \(CX\) gates and an \(RZ\) gate. The third experiment uses an augmented version of this architecture which additionally introduces cycles through \(RZZ\) gates on next-nearest-neighbor terms (e.g., qubits \(0,2\), qubits \(1, 3\), etc.).

ABG denoising is run with \(E=50\) epochs, initial learning rate \(\lambda_0=0.25\), \(M_\mathrm{train}=700\) training samples, \(T_\mathrm{train}=15\) burn-in sweeps, and \(S_\mathrm{out}=4000\) shots. The hyperparameters were fixed across all experiments without per-circuit tuning, driving the mean absolute residual moment error $|\mu_a^{\star} - \bar{\mu}_a^{(E)}|$ down to approximately \(0.014\)--\(0.017\) across all system sizes and block partitions.

In these experiments, ABG denoising is compared against raw \texttt{ibm\_fez} samples, an unanchored Block Gibbs model ($\alpha = 0$), and a factorized one-body product distribution which only matches single-qubit observables, $\langle Z_i \rangle$. The following metrics are reported depending on the test.
\begin{itemize}
    \item \textbf{Marginal Total Variation Distance (TVD):} Mean TVD between exact and empirical marginal distributions across non-overlapping $6$-qubit windows ($[0\dots5], [6\dots11],$ etc.).
    \item \textbf{Effective Sample Size Ratio ($N_\mathrm{eff}/N_s$):} Mean normalized ESS across all multi-qubit observables, estimated from positive autocorrelation lags up to $\min(100, N_s/4)$.
    \item \textbf{Sample Quality ($\mathrm{MMD}^2$):} Multi-scale Gaussian RBF $\mathrm{MMD}^2$ .
\end{itemize}

\begin{figure*}[t!]
    \includegraphics[width=\textwidth]{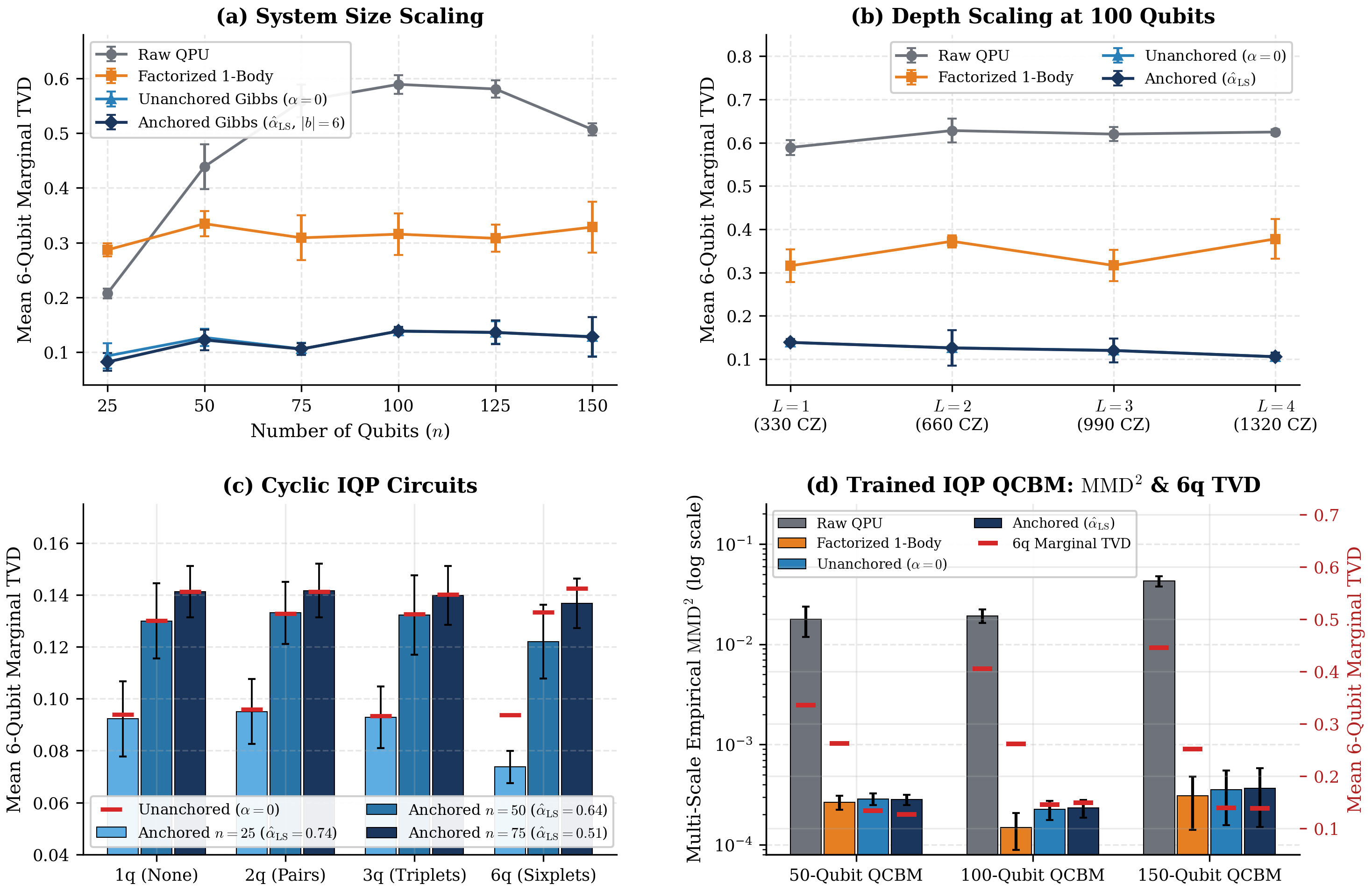}
    \caption{\textbf{Experimental results for all four sets of experiments.} (a) Shows the mean \(6\)-qubit marginal total variation distance (TVD) for single-layer IQP circuits ranging from \(25\) to \(150\) qubits in increments of \(25\). (b)  Shows the mean \(6\)-qubit marginal TVD for multi-layer IQP circuits ranging from \(1\) to \(4\) layers at \(100\) qubits. (c) Shows the mean \(6\)-qubit marginal TVD for cyclic IQP circuits with block sizes \(1,2,3,\text{and } 6\) for the unanchored and anchored approaches for \(25, 50,\text{and } 75\) qubits. (d) Shows the log-scale \(\mathrm{MMD}^2\) (bars) and mean \(6\)-qubit marginal TVD (red markers) for the samples of an IQP QCBM at \(50, 100,\text{and } 150\) qubits for raw QPU samples, \(1\)-body factorized samples, unanchored samples, and anchored denoised samples.
    }
    \label{fig:results}
\end{figure*}

\subsection{System Size Scaling}
In these experiments, a single-layer (\(L = 1\)) baseline IQP circuit is executed at qubit counts \(n \in \{25, 50, 75, 100, 125, 150\}\) with parameters drawn i.i.d. as \(\theta_g \sim \mathcal{U}(-0.55, 0.55)\). The results from these experiments are reported in Figure~\ref{fig:results}(a) and Table~\ref{tab:partition_scaling}.

\subsection{Depth Scaling}
In these experiments, the number of qubits is held constant at \(n=100\) and the number of layers is scaled \(L \in \{2, 3, 4\}\) (reusing the \(L=1\) results from the previous set of experiments). The angles are drawn i.i.d. as \(\theta_g^{(l)} \sim \mathcal{U}(-0.55/\sqrt{L},\, 0.55/\sqrt{L})\) to preserve constant cumulative variance across the various depths. These circuits have a scaling two-qubit \(CZ\) count of \(330, 660, 990, \text{and } 1320\). The results from these experiments are reported in Figure~\ref{fig:results}(b).

\subsection{Cyclic IQP Circuits}
In these experiments, the single-layer cyclic IQP circuit is tested at a restricted subset of qubit counts \(n\in\{25, 50, 75\}\) to showcase the impact of architecture on the ABG denoiser's success. As with the single-layer baseline, the parameters are sampled as \(\theta_g \sim \mathcal{U}(-0.55, 0.55)\). The results from these experiments are reported in Figure~\ref{fig:results}(c) and Table~\ref{tab:cyclic_ablation}.

\subsection{IQP QCBM Sampling}
These experiments first require the definition of a target learning problem. As the focus is not on the learnability of IQP QCBMs, an Ising spin-glass model is defined with couplings exactly aligned with the single- and multi-qubit gates of the baseline IQP circuit. Samples for the training set are obtained using Gibbs sampling. The circuits are initialized with \(\theta_g \sim \mathcal{N}(0, 1/n)\) and trained classically using \texttt{IQPopt} for \(350\) Adam iterations (step size \(0.03\), \(1000\) operators, \(1000\) samples per step) to minimize the Gaussian RBF Maximum Mean Discrepancy (\(\mathrm{MMD}^2\)) with bandwidth \(\sigma\) chosen via the median heuristic of the training set.

Models are trained across \(n=50, 100, \text{and } 150\) qubits. The MMD loss is computed using the samples to check their proximity to the target distribution. The results from these experiments are reported in Figure~\ref{fig:results}(d).

\begin{table*}[t]
\centering
\caption{Effect of Gibbs block size $|b|$ on 6-qubit marginal TVD, normalized effective sample size (ESS), and classical runtime for the baseline IQP circuits on \texttt{ibm\_fez} (mean $\pm$ std across 3 seeds).}
\label{tab:partition_scaling}
\small
\begin{tabular}{llcccc}
\toprule
System Size (Raw TVD) & Block Size ($|b|$) & Unanchored TVD & Anchored TVD & ESS ($N_{\mathrm{eff}}/N_s$) & Runtime (s) \\
\midrule
$n=50$ ($0.4387$) & None ($|b|=1$) & $0.1301 \pm 0.0111$ & $0.1308 \pm 0.0112$ & $0.835$ & $24.01$ \\
 & Pairs ($|b|=2$) & $0.1277 \pm 0.0159$ & $0.1276 \pm 0.0154$ & $0.915$ & $11.61$ \\
 & Triplets ($|b|=3$) & $0.1282 \pm 0.0144$ & $0.1254 \pm 0.0142$ & $0.962$ & $5.46$ \\
 & Sixplets ($|b|=6$) & $0.1268 \pm 0.0160$ & $0.1223 \pm 0.0185$ & $0.973$ & $3.12$ \\
\midrule
$n=100$ ($0.5892$) & None ($|b|=1$) & $0.1372 \pm 0.0073$ & $0.1371 \pm 0.0069$ & $0.857$ & $47.10$ \\
 & Pairs ($|b|=2$) & $0.1392 \pm 0.0098$ & $0.1395 \pm 0.0097$ & $0.913$ & $22.26$ \\
 & Triplets ($|b|=3$) & $0.1383 \pm 0.0109$ & $0.1379 \pm 0.0120$ & $0.952$ & $11.54$ \\
 & Sixplets ($|b|=6$) & $0.1383 \pm 0.0079$ & $0.1385 \pm 0.0079$ & $0.970$ & $6.40$ \\
\midrule
$n=150$ ($0.5066$) & None ($|b|=1$) & $0.1272 \pm 0.0326$ & $0.1276 \pm 0.0319$ & $0.848$ & $70.97$ \\
 & Pairs ($|b|=2$) & $0.1243 \pm 0.0324$ & $0.1243 \pm 0.0326$ & $0.907$ & $32.84$ \\
 & Triplets ($|b|=3$) & $0.1254 \pm 0.0340$ & $0.1251 \pm 0.0343$ & $0.959$ & $16.36$ \\
 & Sixplets ($|b|=6$) & $0.1284 \pm 0.0359$ & $0.1279 \pm 0.0360$ & $0.972$ & $8.86$ \\
\bottomrule
\end{tabular}
\end{table*}

\begin{table*}[t]
\centering
\caption{Comparison of Unanchored ($\alpha=0$) vs.\ Anchored ($\hat{\alpha}_{\mathrm{LS}}$) 6-qubit block Gibbs denoising across the baseline and cyclic IQP topologies, including paired per-circuit improvement $\Delta\mathrm{TVD} = \mathrm{TVD}_{\mathrm{unanchored}} - \mathrm{TVD}_{\mathrm{anchored}}$ (mean $\pm$ std across 3 seeds). Entries are bolded where anchoring reduces the mean TVD in the high-fidelity regime (\(\hat{\alpha}_{\mathrm{LS}} > 0.5\)).}
\label{tab:cyclic_ablation}
\small
\begin{tabular}{llccccc}
\toprule
Topology & Size ($n$) & $\hat{\alpha}_{\mathrm{LS}}$ & Raw QPU TVD & Unanchored TVD & Anchored TVD & $\Delta\mathrm{TVD}$ (Paired) \\
\midrule
Baseline  & $n=25$ & $0.720$ & $0.2072$ & $0.0931 \pm 0.0232$ & $\mathbf{0.0820 \pm 0.0161}$ & $\mathbf{+0.0111 \pm 0.0081}$ \\
 & $n=50$ & $0.489$ & $0.4387$ & $0.1268 \pm 0.0160$ & $0.1223 \pm 0.0185$ & $+0.0046 \pm 0.0064$ \\
 & $n=75$ & $0.328$ & $0.5587$ & $0.1058 \pm 0.0110$ & $0.1057 \pm 0.0105$ & $+0.0002 \pm 0.0013$ \\
\midrule
Cyclic & $n=25$ & $0.737$ & $0.1604$ & $0.0938 \pm 0.0144$ & $\mathbf{0.0737 \pm 0.0061}$ & $\mathbf{+0.0201 \pm 0.0099}$ \\
 & $n=50$ & $0.638$ & $0.2472$ & $0.1333 \pm 0.0151$ & $\mathbf{0.1220 \pm 0.0142}$ & $\mathbf{+0.0113 \pm 0.0037}$ \\
 & $n=75$ & $0.513$ & $0.3375$ & $0.1425 \pm 0.0125$ & $\mathbf{0.1367 \pm 0.0095}$ & $\mathbf{+0.0058 \pm 0.0039}$ \\
\bottomrule
\end{tabular}
\end{table*}

\section{Discussion}

\subsection{System Size and Depth Scaling}
The ABG denoiser successfully reduces the \(6\)-qubit marginal TVD across all tested system sizes and depths, consistently outperforming the \(1\)-body factorized approach. However, on the 1D chain baseline, correlations outside the generator set $\mathcal{G}$ decay rapidly with qubit separation, so matching the $1$-, $2$-, and $3$-body moments in $\mathcal{G}$ already captures the dominant correlation structure of the target distribution. As system size or circuit depth grows and hardware noise overwhelms the weaker higher-order correlations in the raw samples ($\hat{\alpha}_{\mathrm{LS}} \to 0$, e.g., $\hat{\alpha}_{\mathrm{LS}} = 0.328$ at $n=75$ and $0.109$ at $n=150$), the adaptive anchor smoothly decays toward $\alpha = 0$, filtering out corrupted QPU correlations while preserving the primary multi-qubit structure. Thus, having \(\hat{\alpha}_\mathrm{LS}\) converge toward \(\alpha = 0\) at large \(n\) and \(L \geq 2\) is actually optimal shrinkage behavior, not a defect.



\subsection{Cyclic Topologies for Improved Anchoring}
To address the \(1\)D chain hypothesis, additional experiments were executed with a slightly more complex IQP circuit. Two-qubit gates were applied to next-nearest-neighbor qubits, yielding the cyclic IQP circuit. As shown in Figure~\ref{fig:results}(c), the \(6\)-qubit correlations are captured significantly better using the anchored approach than the unanchored approach whenever the block size \(|b| = 6\). Notably, for smaller block sizes, the difference is not as clear. The reasoning for this difference is attributed to the next-nearest-neighbor \(RZZ\) gates which create overlapping triangles across the interaction graph, inducing stronger $4$-, $5$-, and $6$-body correlations in the output distribution that lie outside the $1$- to $3$-body generator set $\mathcal{G}$. Because an empirical block marginal $\hat{p}_{\mathcal{D}}(\mathbf{s}_b)$ can only capture correlations up to order $|b|$, blocks of size $|b| \le 3$ provide no information beyond the orders already constrained by moment matching over $\mathcal{G}$. In contrast, $6$-qubit blocks ($|b|=6$) allow the log-anchor $\ell_b(\mathbf{s}_b)$ to inject empirical $4$- to $6$-body intra-block correlations directly from the QPU samples whenever $\hat{\alpha}_{\mathrm{LS}}$ remains elevated.

Because random parameter draws induce substantial circuit-to-circuit TVD variance across seeds, Table~\ref{tab:cyclic_ablation} also reports the per-instance paired reduction $\Delta\mathrm{TVD} = \mathrm{TVD}_{\mathrm{unanchored}} - \mathrm{TVD}_{\mathrm{anchored}}$. On the cyclic topology, $\Delta\mathrm{TVD}$ remains strictly positive across all tested sizes—reaching $+0.0201 \pm 0.0099$ at $n=25$ and $+0.0113 \pm 0.0037$ at $n=50$—confirming that empirical anchoring yields consistent per-circuit gains whenever hardware fidelity remains moderate.

Through \(n=75\) qubits, anchored has a consistently lower TVD than unanchored, though that improvement is visibly decreasing with qubit count, as expected. While this approach enables capturing higher-order correlations present in the QPU samples, it cannot do so in cases where the QPU samples are too noisy (i.e., the higher-order correlations are no longer present in the samples). Thus, this approach still depends somewhat on the system's noise for the success of the anchoring, but the adaptive anchoring scheme still shows consistent, significant improvement over the raw QPU sample TVD.

\subsection{Block Size Ablation}
As shown in Table~\ref{tab:partition_scaling}, performing Block Gibbs sampling with increasing block sizes significantly reduces runtime while improving Markov chain mixing efficiency (ESS) and maintaining consistent marginal TVD. However, regardless of block size, these runs of ABG only fit up to \(3\)-body observables, whereas the TVD evaluates up to \(6\)-body observables. Because larger blocks do not add higher-order interaction information to the model, setting \(|b|=6\) does not consistently outperform \(|b|=3\) in TVD, improving only Markov chain mixing and runtime. Additionally, ESS scales favorably with block size, indicating fewer wasted iterations during Gibbs sampling (i.e., more independent samples are produced within the same number of iterations).

\subsection{IQP-QCBM Generative Quality}
Perhaps surprisingly, the IQP-QCBM \(\mathrm{MMD}^2\) benchmarks show no performance advantage for ABG denoising over the \(1\)-body factorized baseline, although both methods substantially outperform raw QPU samples, yielding up to a \(117\times\) improvement at \(n=150\) qubits. This result stems from the spectral properties of the maximum mean discrepancy (MMD) loss. Under standard bitstring kernels, low-weight parity observables carry substantially greater weight in the MMD objective than any individual higher-body observable. Consequently, MMD is predominantly sensitive to single-body and low-order marginals, which the \(1\)-body factorized model already captures accurately. In contrast, the \(6\)-qubit marginal TVD evaluations demonstrate that ABG denoising preserves multi-qubit correlations that MMD fails to capture.

\subsection{Operational Regimes}
Taken together, these benchmarks reveal two distinct operational regimes governed by the closed-form fidelity estimator $\hat{\alpha}_{\mathrm{LS}}$:
\begin{itemize}
    \item \textbf{Hardware-Assisted Regime ($\hat{\alpha}_{\mathrm{LS}} \gtrsim 0.5$):} On moderate-depth and cyclic circuits (e.g., $n=25$ baseline and cyclic circuits up to $n=75$, where $\hat{\alpha}_{\mathrm{LS}} \in [0.513, 0.737]$), QPU samples retain genuine $4$- to $6$-body correlations beyond the generator set $\mathcal{G}$. Using $6$-qubit blocks, ABG's empirical log-anchor extracts these higher-order correlations directly from hardware shots, yielding statistically consistent per-circuit TVD gains over purely classical moment matching.
    \item \textbf{Classical Fallback Regime ($\hat{\alpha}_{\mathrm{LS}} \to 0$):} Beyond the hardware coherence horizon ($n \ge 100$ or depth $L \ge 2$, up to $1{,}320$ CZ gates), accumulated two-qubit gate noise attenuates multi-qubit QPU correlations toward the maximally mixed state ($\hat{\alpha}_{\mathrm{LS}} \to 0.109$ at $n=150$). Rather than allowing noisy hardware marginals to bias the sampler, $\hat{\alpha}_{\mathrm{LS}}$ automatically zeroes out the empirical anchor, gracefully reducing ABG to a fast, polynomial-time classical Boltzmann sampler that still reduces marginal TVD by over $4\times$ relative to raw QPU outputs.
\end{itemize}

\section{Limitations and Conclusion}
\subsection{Limitations and Future Work}
Anchored Block Gibbs (ABG) requires access to low-body target expectations, \(\mu_a^\star\), which are classically computable for IQP circuits. This approach is generalizable to other circuits as long as those expectation values can be obtained, either through classical methods for certain circuit families or using error-mitigated hardware observables (e.g., via ZNE or Pauli twirling) for general non-commuting circuits. Regardless of circuit, the efficacy of this approach diminishes as hardware noise increases, especially as higher-order correlations vanish under noise. Future work may explore incorporating additional circuit-level error suppression before denoising. Additionally, this approach is limited with respect to block size, since ABG performs exact block enumeration which scales as \(O(2^{|b|})\), restricting exact marginalization to modest block sizes. To scale beyond the limitations induced by exact enumeration, future work may explore approximation methods.

\subsection{Conclusion}
This paper introduced the Anchored Block Gibbs (ABG) denoiser with adaptive anchoring to QPU samples and presented empirical evidence scaling to \(n=150\) qubits on \texttt{ibm\_fez}, reducing \(6\)-qubit marginal TVD by up to \(4.3\times\) and trained QCBM \(\mathrm{MMD}^2\) by up to \(117\times\), demonstrating its effectiveness in denoising IQP circuits. By combining classically tractable moment matching with a closed-form depolarizing fidelity anchor, ABG enables practical sampling from classically trained IQP QCBMs on noisy quantum hardware.



\section*{Software and Data}
The Anchored Block Gibbs denoising package and the Jupyter notebook containing the experiments run for this paper can be found at https://github.com/gdeluca1/anchored-block-gibbs.


\section*{Acknowledgements}

We acknowledge the use of IBM Quantum services for this work. The views expressed are those of the authors, and do not reflect the official policy or position of IBM® or the IBM Quantum team.



\newpage 

\section*{AI Use Statement}
LLMs were used for initial experimental prototyping, literature review, and copyediting.

\section*{Impact Statement}
This paper presents work whose goal is to leverage classical Machine Learning to advance the fields of Quantum Machine Learning and Quantum Computing. There are many potential societal consequences of our work, especially for advancing near-term quantum applications where sampling from hardware was previously prohibitive due to noise.


\bibliography{references}
\bibliographystyle{icml2027}

\newpage
\appendix
\onecolumn

\setcounter{table}{0}
\renewcommand{\thetable}{\thesection.\arabic{table}}

\section{M3 Test Results} \label{app:m3_results}
\begin{table}[h!]
\centering
\small
\caption{\textbf{Comparison of Raw, M3, and Block Gibbs (\(|b|=6\))} across all benchmark suites. Secondary metrics are reported in parentheses next to each applicable suite header (MAE for System-Size Scaling; $\text{MMD}^2$ for IQP-QCBM). M3 yields virtually zero improvement over the unmitigated raw baseline in all regimes.}
\label{tab:m3_comparison}
\begin{tabular}{@{}l ccc ccc@{}}
\toprule
\multirow{2}{*}{\textbf{Benchmark}} & \multicolumn{3}{c}{\textbf{6q TVD} ($\downarrow$)} & \multicolumn{3}{c}{\textbf{Secondary Metric} ($\downarrow$)} \\
\cmidrule(lr){2-4} \cmidrule(l){5-7}
 & \textbf{Raw} & \textbf{M3} & \textbf{Block Gibbs} & \textbf{Raw} & \textbf{M3} & \textbf{Block Gibbs} \\
\midrule
\multicolumn{7}{@{}l}{\textit{1. System Size Scaling (Secondary: MAE; M3 runtime: $0.32\text{s} - 0.83\text{s}$)}} \\
$n=25$  & 0.2072 & $0.2073 \pm 0.0088$ & $\mathbf{0.0820 \pm 0.0161}$ & 0.1189 & 0.1190 & \textbf{0.0127} \\
$n=50$  & 0.4387 & $0.4387 \pm 0.0409$ & $\mathbf{0.1223 \pm 0.0185}$ & 0.2320 & 0.2320 & \textbf{0.0142} \\
$n=75$  & 0.5587 & $0.5587 \pm 0.0299$ & $\mathbf{0.1057 \pm 0.0105}$ & 0.2509 & 0.2509 & \textbf{0.0145} \\
$n=100$ & 0.5892 & $0.5892 \pm 0.0170$ & $\mathbf{0.1385 \pm 0.0079}$ & 0.2618 & 0.2618 & \textbf{0.0154} \\
$n=125$ & 0.5807 & $0.5807 \pm 0.0161$ & $\mathbf{0.1361 \pm 0.0216}$ & 0.2961 & 0.2961 & \textbf{0.0152} \\
$n=150$ & 0.5066 & $0.5066 \pm 0.0111$ & $\mathbf{0.1279 \pm 0.0360}$ & 0.3330 & 0.3330 & \textbf{0.0141} \\
\midrule
\multicolumn{7}{@{}l}{\textit{2. Circuit Depth Scaling ($n=100$)}} \\
$L=2$ ($\text{CZ}=660$)  & 0.6282 & $0.6282 \pm 0.0274$ & $\mathbf{0.1257 \pm 0.0409}$ & --- & --- & --- \\
$L=3$ ($\text{CZ}=990$)  & 0.6201 & $0.6201 \pm 0.0160$ & $\mathbf{0.1197 \pm 0.0272}$ & --- & --- & --- \\
$L=4$ ($\text{CZ}=1320$) & 0.6249 & $0.6249 \pm 0.0065$ & $\mathbf{0.1053 \pm 0.0099}$ & --- & --- & --- \\
\midrule
\multicolumn{7}{@{}l}{\textit{3. Cyclic IQP}} \\
$n=25$ & 0.1604 & 0.1605 & \textbf{0.0737} & --- & --- & --- \\
$n=50$ & 0.2472 & 0.2472 & \textbf{0.1220} & --- & --- & --- \\
$n=75$ & 0.3375 & 0.3375 & \textbf{0.1367} & --- & --- & --- \\
\midrule
\multicolumn{7}{@{}l}{\textit{4. Trained IQP-QCBM (Secondary: $\text{MMD}^2$)}} \\
$n=50$  & 0.3357 & 0.3357 & \textbf{0.1268} & 0.01782 & 0.01778 & \textbf{0.00028} \\
$n=100$ & 0.4051 & 0.4051 & \textbf{0.1489} & 0.01922 & 0.01950 & \textbf{0.00023} \\
$n=150$ & 0.4450 & 0.4450 & \textbf{0.1386} & 0.04271 & 0.04226 & \textbf{0.00037} \\

\bottomrule
\end{tabular}
\end{table}


\end{document}